\documentclass[letterpaper, twocolumn, 10pt]{article}
\usepackage{usenix}

\usepackage{array}
\usepackage{booktabs}
\usepackage{calc}
\usepackage{caption}
\usepackage{color}
\usepackage{comment}
\usepackage{microtype}
\usepackage{fvextra}
\input{src/highlight.tex}
\usepackage{paralist, enumitem}
\usepackage{subcaption}
\usepackage[most]{tcolorbox}
\usepackage{tikz}
\usepackage{xcolor}

\newcommand{\ch}[1]{\textcolor{blue}{CH: #1}}
\renewcommand{\ch}[1]{}

\newcommand{\mclearpage}{}
\newcommand{\mmclearpage}{}

\begin{document}
\date{}
\title{\Large\textbf{BinVulGen: Automatic~Generation of Vulnerability~Datasets by Certified~Injection~of~Defects Using LLMs}}
\author{
{\rm Sima Arasteh\textsuperscript{1}\quad Pegah Jandaghi\textsuperscript{1}\quad Aaron Portnoy\textsuperscript{2}}\\
{\rm Mukund Raghothaman\textsuperscript{1}\quad Christophe Hauser\textsuperscript{2}}\\[0.6em]
\textsuperscript{1}University of Southern California\quad
\textsuperscript{2}Dartmouth College\\[0.6em]
{\small\tt arasteh@usc.edu\quad jandaghi@usc.edu\quad aaron.portnoy@dartmouth.edu}\\
{\small\tt raghotha@usc.edu\quad christophe.hauser@dartmouth.edu}
}
\maketitle

\begin{abstract}

The application of machine learning to vulnerability discovery requires large, representative
training datasets. Creating such datasets, however, is often the most time-consuming part of
developing and benchmarking vulnerability detection tools. Existing approaches rely on laborious
manual curation of historical vulnerabilities or include synthetic codebases with artificially
injected bugs. Recent efforts have attempted to automate this process, but these automation systems
cannot guarantee that the resulting codebases compile or that the injected bugs are certified as
exploitable vulnerabilities. Consequently, current datasets are either too small for effective
training, unrepresentative of real-world bugs, or compromised by uncompilable and unverified
samples.

In this paper, we introduce BinVulGen, an automated system that constructs a large dataset of
vulnerable real-world programs, guaranteeing successful compilation and the validated presence of a
specific vulnerability type. BinVulGen leverages large language models (LLMs) to inject realistic
vulnerabilities into existing real-world functions, and certifies the presence of the vulnerability
in the modified functions by performing differential fuzzing of the original and mutated versions.

Using this pipeline, we construct a large-scale dataset of 5,402 vulnerable samples spanning both
source code and binary representations, covering six vulnerability classes: heap-use-after-free
(CWE-416), double-free (CWE-415), stack buffer overflow (CWE-121), heap buffer overflow (CWE-122),
memory leaks (CWE-401), and invalid heap frees (CWE-590). We further validate the utility of this
dataset by training four state-of-the-art machine learning-based vulnerability detection models, two
operating at the source code level and two at the binary level; evaluation on both synthetic and
real-world vulnerability datasets demonstrates the effectiveness of our approach.

\end{abstract}

\mclearpage \section{Introduction}
\label{sec:intro}

Machine-learning-based vulnerability discovery tools~\cite{feng2016scalable,
xu2017neural, wang2022jtrans, grieco2016toward, tian2020bvdetector, eschweiler2016discovre,
arasteh2024binhunter, arakelyan2021bin2vec, ding2019asm2vec} require large datasets of vulnerable code. These datasets~\cite{wang2024reposvul, chen2023diversevul, nikitopoulos2021crossvul, ni2024megavul, arasteh2025binpool, ding2024vulnerability, fan2020ac} are widely used for both training and subsequent benchmarking and evaluation.
 Ideally, such datasets should include a diverse set of real-world vulnerable and
patched programs, provide examples of the multiple ways in which the same vulnerability may manifest
(e.g., different forms of use-after-free), and cover various types of vulnerabilities and
programming styles.

Dataset construction is commonly the most difficult and time-consuming task. We categorize existing research efforts for creating vulnerability datasets into two broad categories. The first collects real-world vulnerabilities by crawling the National Vulnerability Database (NVD) and other CVE repositories~\cite{wang2024reposvul, ni2024megavul, ruan2024vulzoo, nikitopoulos2021crossvul, chen2023diversevul}. These efforts suffer from several shortcomings: \begin{inparaenum}[(\itshape a\upshape)] \item they are limited to the source-code level~\cite{nikitopoulos2021crossvul, ni2024megavul, ruan2024vulzoo}, leaving binary compilation as a separate challenge, with no uniform, automated build system for producing binaries without manual effort; \item they exhibit an imbalanced distribution across vulnerability classes, with a disproportionately large number of samples for some CWEs and very few for others; and \item they contain instances with noisy labels, e.g., patches that are linked to a CVE but do not actually fix the underlying vulnerability. Croft et al.~\cite{croft2023data}, for instance, report that 20--71\% of vulnerability labels are inaccurate and up to 47\% are inconsistent, which directly degrades the performance of models trained on such data. \end{inparaenum}

The second category addresses the cost of manual dataset
collection through automated generation systems. The strong
performance of large language models (LLMs) has led to their
widespread adoption across a variety of
tasks~\cite{alizadeh2026blackbox, alizadeh2026contention, aghdam2026mednav, du2026vul, xiao2026prompt, chen2021evaluating},
including automated vulnerability injection. While some
approaches apply transformation rules for data augmentation~\cite{qi2024enhancing}, the majority rely on machine learning techniques and,
more recently, LLMs to inject vulnerabilities into source
code~\cite{nong2024vinj, nong2023vulgen, yi2026exploring, nong2024vgx, bosnak2025explicit, lbath2025aviator, daneshvar2026vulscriber, wuvulinject}. However, a major limitation of these approaches is that they offer no guarantee that the modified code compiles or that the injected vulnerability is actually present and exploitable. Rather than verifying that the modified code compiles, injected vulnerabilities are typically validated using lightweight techniques such as syntax checking, or through the reverse application of bug-fixing edits mined from corpora of real-world vulnerable samples and their corresponding fixes~\cite{nong2023vulgen, nong2024vinj}.
Moreover, to confirm the existence of injected bugs, some researchers manually write exploits~\cite{nong2024vgx} for a small subset of the dataset, apply symbolic execution~\cite{bosnak2025explicit}, or use LLMs to assess the validity of injected vulnerabilities~\cite{wuvulinject}. As a result, these datasets cannot be directly used for binary-level vulnerability detection, which requires successful compilation to produce executable binaries. 

Since no large-scale, binary-level vulnerability dataset exists for training, many learning-based approaches~\cite{arakelyan2021bin2vec, ding2019asm2vec, wang2022jtrans, feng2016scalable} instead train models for binary similarity detection, formulating binary vulnerability detection as a similarity-matching problem rather than direct classification. Specifically, they determine whether a test program or function is vulnerable by comparing it against known vulnerable and benign code.

To address these limitations, we developed BinVulGen, the first automated system capable of generating large-scale vulnerability datasets, at both the source and binary levels, without human intervention and with guaranteed compilation and validation, a combination that no prior injection technique has achieved.

BinVulGen begins by injecting defects into real-world open-source code from the OSS-Fuzz framework, which comprises more than a hundred C/C++ projects. We leverage OSS-Fuzz's build scripts together with AddressSanitizer~\cite{ASAN} and LibFuzzer~\cite{LibFuzzer} to guarantee compilation and validate bug existence, respectively. A key challenge in bug validation using fuzzers is the reachability problem: a fuzzer can only trigger a vulnerability if it can actually reach the injected code. We address this challenge by leveraging the fuzzing seeds provided by OSS-Fuzz to accumulate the set of reachable functions across all code repositories. We then prompt the LLM to inject a specific type of vulnerability into each reachable function and confirm that\begin{inparaenum}[(\itshape a\upshape)] \item the mutated program compiles successfully, and \item  the fuzzer can discover an input that triggers the vulnerability in the mutated version but not in the original. \end{inparaenum}

Using this pipeline with Gemini 2.5 Pro~\cite{gemini}, we synthesize vulnerable code samples spanning six classes: heap use-after-free (CWE-416), double-free (CWE-415), stack buffer overflow (CWE-121), heap buffer overflow (CWE-122), memory leaks (CWE-401), and invalid heap frees (CWE-590), resulting in a dataset of 5,402 compilable, vulnerability-certified programs.

We show the utility of our generated dataset by using it to train two source-level vulnerability detectors, Linevul~\cite{fu2022linevul} and Devign~\cite{zhou2019devign}, and two binary vulnerability detectors BinHunter~\cite{arasteh2024binhunter} and
Bin2Vec~\cite{arakelyan2021bin2vec}. Our experimental results show that LineVul, when trained on the BinVulGen dataset and evaluated on PrimeVul and BinPool, achieves an average recall (across all CWEs) of 0.57 and 0.83, respectively. Devign, trained on the same BinVulGen dataset, achieves an average recall of 0.77 on PrimeVul and 0.66 on BinPool.

For binary-level vulnerability detection, BinHunter and Bin2Vec, when trained on BinVulGen and evaluated on the Juliet Test Suite, achieve recalls of 0.74 and 0.67, respectively, compared to 0.81 and 0.79 reported in their original papers, where both models were trained and tested on the Juliet Test Suite. Overall, these results indicate the usefulness of our approach in automatically generating large datasets of provably vulnerable code for subsequent use in training classifiers.

We summarize our list of contributions:
\begin{enumerate}
\item We propose BinVulGen, the first automated system for generating large-scale datasets of real-world vulnerable and patched programs that can guarantee successful compilation and validation of the injected bug type, requiring no human intervention.
\item A reachability-guided injection strategy that uses OSS-Fuzz's existing fuzzing seeds to identify functions reachable by a project's harnesses, focusing LLM-based vulnerability injection on code that can plausibly be exercised by a fuzzer.
\item A dataset of 5,402 vulnerable functions spanning 6 CWE categories (CWE-416, CWE-415, CWE-121, CWE-122, CWE-401, CWE-590),at both source and binary levels.
\item An empirical evaluation training two source-level detectors (LineVul, Devign) and two binary-level detectors (BinHunter, Bin2Vec) on the dataset, demonstrating the dataset's suitability for downstream training and benchmarking.
\end{enumerate}

We begin a review of existing training datasets and construction approaches in Section~%
\ref{sec:related}. Next, Sections~\ref{sec:design} and~\ref{sec:impl} describe the overall design of
our approach and implementation details, respectively. Finally, we describe our experimental
evaluation in Section~\ref{sec:eval}. We conclude with a brief discussion of the limitations of our approach in
Section~\ref{sec:limits}.

\mclearpage \section{Related Work}
\label{sec:related}

Following the taxonomy of ARVO~\cite{mei2026arvo}, vulnerability datasets can be broadly categorized
according to their construction as \emph{crafted}, \emph{collected}, or \emph{generated}.

\mclearpage
\paragraph{Crafted vulnerability datasets.}

Crafted datasets rely on manual effort to construct or prepare vulnerabilities for security
research.
The Juliet Test Suite~\cite{meade2012juliet} is a widely used example containing manually
constructed vulnerable and non-vulnerable C/C++ programs covering more than 100 CWE types. Its
explicit labels and large number of samples per CWE make it suitable for both training and
evaluation. Juliet is also readily compilable and has therefore been used to train binary-level
vulnerability detectors such as Bin2Vec~\cite{arakelyan2021bin2vec} and BVDetector~%
\cite{tian2020bvdetector}. However, Juliet vulnerabilities are artificial, follow predefined
patterns, and generally occur in small programs, limiting their resemblance to vulnerabilities in
production software.

Other crafted datasets prioritize realistic and reproducible vulnerabilities for evaluation. For
example, Magma~\cite{hazimeh2020magma} manually backports historical vulnerabilities into recent versions of
real-world programs and provides triggering inputs for fuzzing evaluation. Such datasets offer
high-quality executable vulnerabilities, but their construction requires substantial
per-vulnerability effort and consequently limits their scale. They are therefore primarily used
as evaluation benchmarks rather than as large training corpora.

\mclearpage
\paragraph{Collected vulnerability datasets.}

A second line of work collects vulnerabilities that have occurred naturally in real-world software.
Examples include BigVul~\cite{fan2020ac},  CrossVul~%
\cite{nikitopoulos2021crossvul}, DiverseVul~\cite{chen2023diversevul}, ReposVul~%
\cite{wang2024reposvul}, MegaVul~\cite{ni2024megavul}, and PrimeVul~\cite{ding2024vulnerability}, which have been variously mined from vulnerability databases, issue
trackers, and version-control histories.

Such datasets provide considerably more data than manually crafted benchmarks, as a result of which
they are widely used for training and evaluating source-level vulnerability detectors. Still, their
labels, which are inferred from vulnerability-fixing commits, may be noisy when the commit contains
changes that are unrelated to the vulnerability.

Some recent datasets such as ARVO~\cite{mei2026arvo} build on historical vulnerabilities that were
discovered using OSS-Fuzz. This results in a large, high-quality set of reproducible
vulnerabilities which is valuable for fuzzing, vulnerability reproduction, patching, and other
dynamic analyses. On the other hand, ARVO also inherits the naturally occurring vulnerability
distribution of OSS-Fuzz, as a result of which the number of samples available for each individual
CWE type is insufficient for the per-CWE supervised training considered in this work.

The situation is particularly problematic for learning binary program analyzers: we note that
instead of being directly trained on vulnerability datasets, many systems such as Genius~%
\cite{feng2016scalable}, Gemini~\cite{xu2017neural}, and JTrans~\cite{wang2022jtrans} are instead
first trained as similarity-detection systems learned from source programs compiled using different
compilers, architectures, and optimization levels, and only later used as vulnerability detectors
by measuring the similarity between test programs and known samples of vulnerable code.

\mclearpage
\paragraph{Generated vulnerability datasets.}

Starting with LAVA~\cite{dolan2016lava}, there have been a number of examples of datasets of injected
defects. Examples include VulInject~\cite{wuvulinject}, VDDA~\cite{qi2024enhancing}, VulGen~%
\cite{nong2023vulgen}, VGX~\cite{nong2024vgx}, and VulScribeR~\cite{daneshvar2026vulscriber}.

While LAVA was motivated by applications in benchmarking fuzzers, the remaining systems were---%
similar to us---motivated by applications in training and evaluating vulnerability detection tools.

Overall, they rely on a variety of approaches, such as inserting magic-value checks to trigger
buffer overflows (LAVA), mining vulnerability-fixing patterns from CVEfixes and attempting to
revert these patches at matching locations in benign projects (VulInject), and using LLMs to
identify injection locations and apply defect-introducing transformations from patterns mined from
historical vulnerabilities (VulGen and VGX).

They subsequently measure the injection success rate (defined as the syntactic well-formedness of
the transformed program) and perform validation by checking whether a bug was indeed introduced and
attempting to identify the type of the injected bug. However, we note that they simply check the
syntactic well-formedness of the individual function / compilation unit and do not attempt to
check whether the entire project builds. As a result, they tend to overestimate compilation rates.
For example, while VulInject reports a 93.4\% injection success rate, we find in our experimental
evaluation that the compilation rate is closer to 21.4\%.

We also note that their validation process is either manual and time-consuming or relies on proxies
(such as through symbolic execution or asking an LLM to confirm the existence of the bug). As such,
these systems provide limited control over the target function and the type of the injected
vulnerability, once again making them unsuitable for training per-CWE binary vulnerability
classifiers.

\mclearpage \section{The Design of the BinVulGen Pipeline}
\label{sec:design}

\begin{figure*}
\centering
\includegraphics[width=\textwidth]{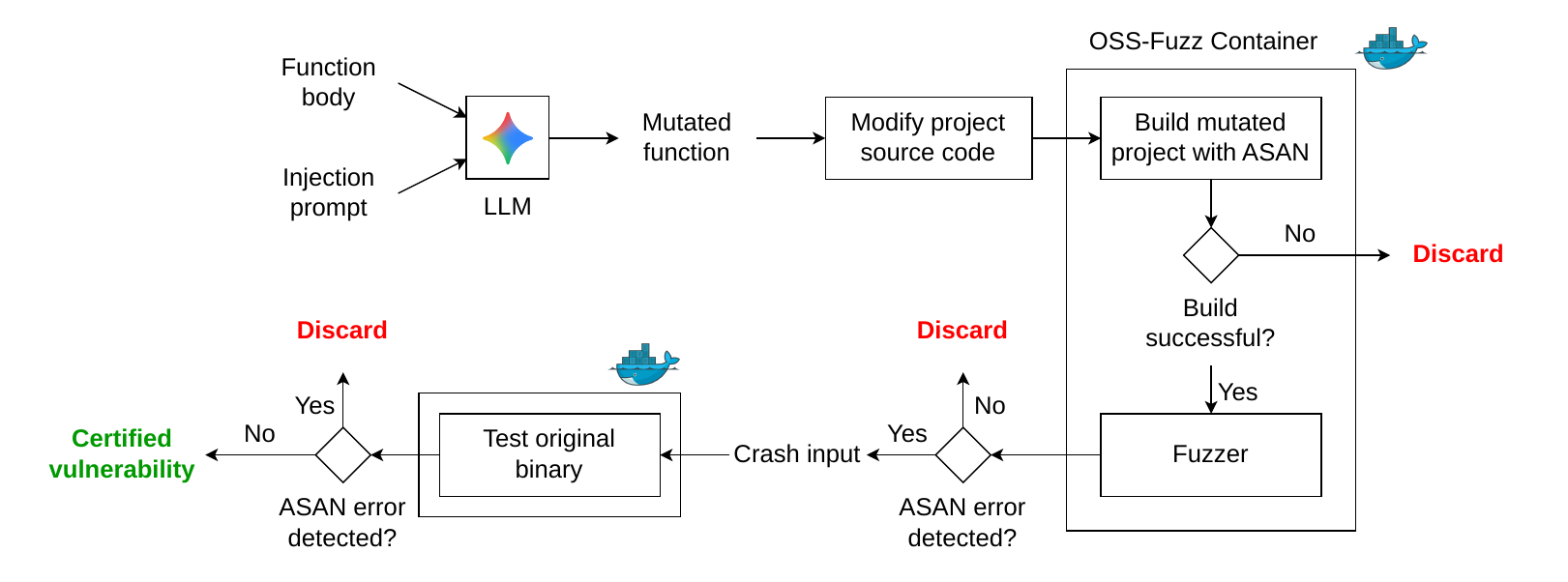}
\caption{
  Overview of BinVulGen defect injection workflow. We use an LLM to inject a vulnerability into the
  body of a target function, build the mutated project with the sanitizer enabled, and run the
  mutated on the mutated binary. If an ASAN error of the appropriate kind is detected, then the crash
  input is logged and supplied to the original unmodified binary. If the original binary does not
  crash, then we can guarantee that the generated patch results in a \emph{new}, \emph{reachable},
  and \emph{triggerable} instance of the class of vulnerability in question. If the build is unsuccessful or no sanitizer error is observed, then the patch is discarded. If the original
  binary also triggers the same error on the same input, then the patch can be ruled out as being
  the cause of the crash.}
\label{fig:design}
\end{figure*}

We describe our overall defect injection pipeline in Figure~\ref{fig:design}. In the rest of this
section, we will describe its principal components: identifying target functions for vulnerability
injection (Section~\ref{sub:design:reach}), the LLM prompt requesting defect injection
(Section~\ref{sub:design:inj}), and the building and certification phases (Sections~%
\ref{sub:design:comp} and~\ref{sub:design:cert} , respectively).

\paragraph{Background.}

Our implementation of the BinVulGen pipeline is predicated on three major pieces of infrastructure:
the commercial availability of highly powerful LLMs (we use Gemini-2.5-Pro~\cite{gemini}), OSS-Fuzz,
Google's large-scale continuous fuzzing-as-a-service initiative~\cite{OSSFuzz}, and AddressSanitizer, a
dynamic instrumentation framework to detect illegal memory operations~\cite{ASAN}.

The OSS-Fuzz service is provided to a collection of (as of writing this paper) 1,336 projects, of
which 141 projects are written in either the C or C++ programming languages. Most conveniently, the
OSS-Fuzz repository includes a uniform Docker-based build system  and uniform scripts to enable
fuzzing of each of these projects. An important difficulty when fuzzing programs is in getting the
randomly generated inputs to reach functions deep within the codebase: OSS-Fuzz includes a number of
harnesses / entry points that help the fuzzer to directly reach and explore deeper parts of the
program logic.

\mmclearpage \subsection{Identifying Injection Targets}
\label{sub:design:reach}

The first question that we need to answer as part of the BinVulGen pipeline involves selecting the
functions which we wish to present to the LLM for vulnerability injection. In principle, each
function in each C and C++ project can be subjected to this injection process. However, this would
be wasteful of LLM, compilation, and fuzzing resources, because a large number of these functions
are unlikely to be readily reachable from the fuzzing harness. As a compromise, we consider the
corpus of fuzzing seeds included as part of the project, execute each of these projects with these
initial fuzzing seeds, and use coverage instrumentation to gather the set of readily reachable
functions. 47 of the 141 C / C++ projects in OSS-Fuzz make these fuzzing seeds publicly accessible,
while the remaining projects restrict access to these seeds. Using LLVM's coverage tools on these
47~projects yields a set of approximately 30,000 reachable binary functions.

\begin{figure}
\centering
\includegraphics[width=\columnwidth]{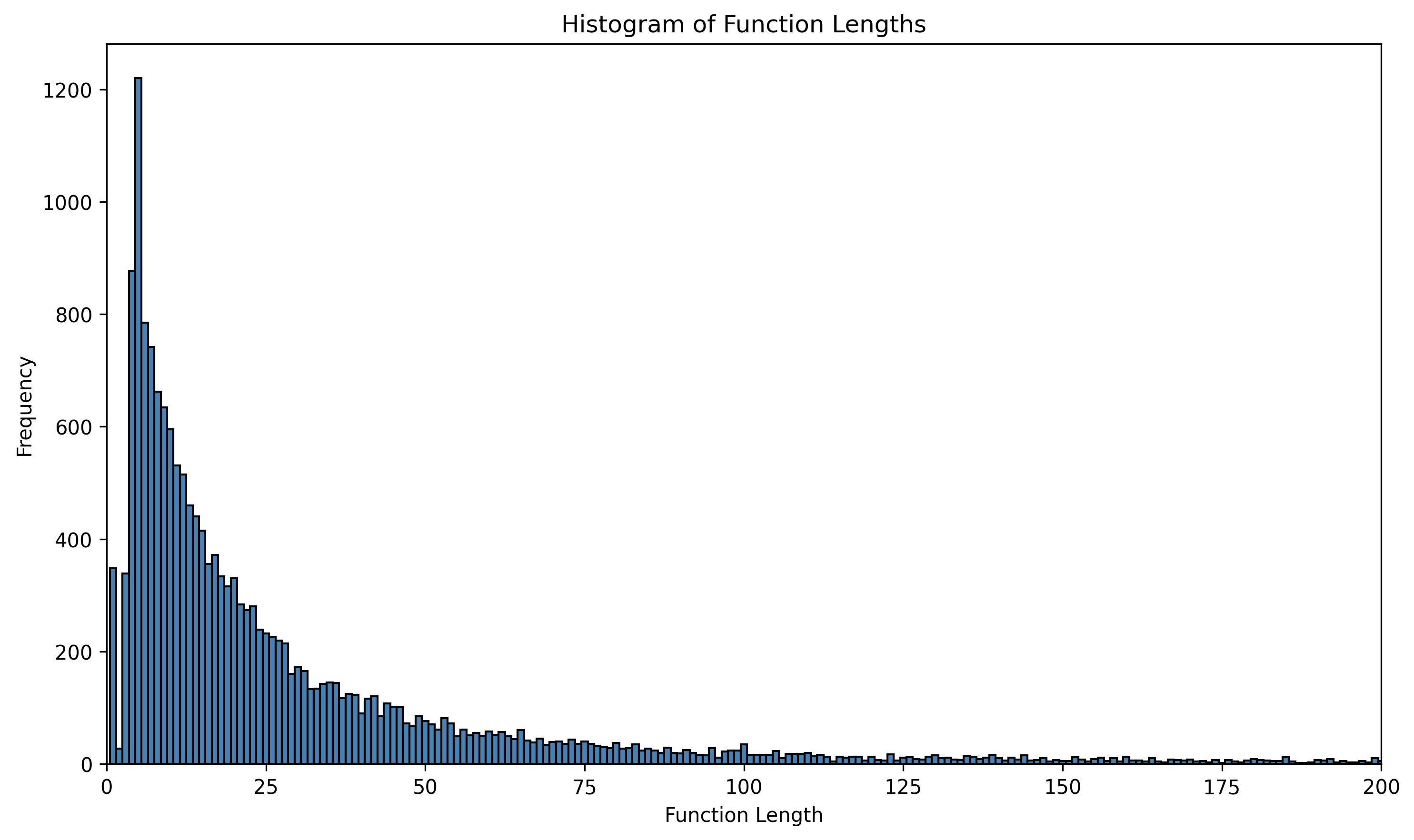}
\caption{The histogram of function lengths extracted from C and C++ projects in OSS-Fuzz.}
\label{fig:design:reach:hist}
\end{figure}

To extract the corresponding source-level function bodies for the reachable binary functions, we
perform a binary-to-source mapping procedure. Starting from the set of reachable binary symbols
obtained from coverage analysis, we first demangle C++ symbols to recover human-readable function
signatures. The demangled symbols are then normalized by removing template parameters and argument
lists and decomposed into hierarchical components such as namespaces, classes, and function names.
In parallel, we parse the source code of each OSS-Fuzz project using Tree-sitter~%
\cite{brunsfeld2018tree} to construct a structured representation of all C and C++ functions,
including their enclosing namespaces, classes, and structs. A reachable binary function is mapped to
a source-level function if its normalized symbol components match the corresponding container
hierarchy and function name extracted from the Tree-sitter-based source analysis.

This mapping process is inherently challenging for C++ projects and leads to unavoidable losses.
First, multiple C++ template instantiations may generate distinct binary symbols that correspond to
a single source-level function definition, which results in symbol collisions during source-level
matching. Second, complex C++ language features such as deeply nested namespaces, template
specialization, anonymous types, and macro-expanded constructs can cause Tree-sitter to incompletely
or incorrectly recover the full container hierarchy, which prevents reliable identification of all
enclosing scopes in some cases. Due to these factors, only a subset of reachable binary functions
can be unambiguously mapped to source-level function bodies. Overall, approximately 18,000 of the
previously identified reachable binary functions can be reliably mapped to source code and extracted
for subsequent analysis.

We show the histogram of the lengths of these functions in Figure~\ref{fig:design:reach:hist}.
Because our focus is on economically injecting non-trivial vulnerabilities into the source code of
these functions, we restrict our attention to only those functions between 5 and 50~lines. As can be
seen in Figure~\ref{fig:design:reach:hist}, the majority of source-level reachable functions are
preserved despite the application of this filter, resulting in a final set of approximately
13,000 functions which we select to serve as injection targets.

Each function is represented in a structured form that captures the original and
vulnerability-injected implementations, along with key metadata such as the project name, function
signature, source file path, and enclosing context including namespaces, classes, and structs. The
representation also records function boundaries and corresponding source-code lines / location.

\mmclearpage \subsection{Vulnerability Injection}
\label{sub:design:inj}

We use Gemini-2.5-Pro to inject different types of vulnerabilities into source code. We selected
this model because our early experiments showed strong performance in generating syntactically valid
C and C++ code. While large open-source LLMs such as Qwen3-32B~\cite{qwen3technicalreport} also demonstrated good
performance, limited GPU availability precluded its ultimate use in our final pipeline.

For each function selected in the previous step, we prompt the LLM to inject a vulnerability of a
specified kind, such as a heap use-after-free (CWE-416), into the function body. The prompt template
may be found in Appendix~\ref{app:template}.
The injection is deliberately restricted to the scope of a single function, and all injected
vulnerabilities are intra-procedural. Extending this approach to support inter-procedural
vulnerability injection is left as future work. In this phase, we rely on the LLM's generative
capability to inject vulnerabilities. In Section~\ref{sub:eval:realism}, we study its effectiveness in
producing realistic and complex real-world vulnerabilities.

One complication encountered during the vulnerability injection phase is the set of guardrails / ethical
restrictions imposed by commercial LLMs. The injection of vulnerable code into real-world software
projects can be interpreted as facilitating malicious behavior, and this frequently causes LLMs to
refuse such requests. To address this limitation, we explicitly contextualize the task within an
ethical and research-driven framework as shown in the prompt template in Appendix~%
\ref{app:template}. Specifically, we note the importance of vulnerability discovery tools, note the
crucial need for datasets in training and evaluating these tools, and clarify that the injected
vulnerabilities are solely intended for academic research and defensive security evaluation. We also
emphasize to the LLM that the generated samples will not be used for malicious purposes, but
exclusively to support vulnerability detection research. Still, research of this kind raises
important ethical considerations, some of which we discuss in Appendix~\ref{app:ethics}.

We additionally include a set of constraints in the prompt to reduce common build errors. These
include prohibiting the introduction of unused variables and ensuring that all required libraries
are included for any invoked functions. For each target function, we also provide contextual
information about the project from which it is drawn (e.g., MuPDF). Our results indicate that since
LLMs possess prior knowledge of widely used open-source projects and have been exposed to their
source code during training, this contextual information helps them generate more realistic,
project-specific vulnerabilities.
For example, as shown in Figure~\ref{fig:design:inj:fz-uaf}, when asked to inject a
heap-use-after-free vulnerability into a function drawn from the MuPDF codebase, the LLM correctly
employed MuPDF's internal memory allocation and deallocation routines. See the highlighted lines in
Figure~\ref{fig:design:inj:fz-uaf}.

\begin{figure}
\centering

\begin{subfigure}[t]{0.45\textwidth}
\begin{Verbatim}[commandchars=\\\{\},
  numbers=left,
  fontsize=\small,
  frame=lines,
  breaklines,
  highlightlines={21,23},
  highlightcolor=orange!25]
\PYG{n}{fz\PYGZus{}stream}\PYG{+w}{ }\PYG{o}{*}
\PYG{n+nf}{fz\PYGZus{}open\PYGZus{}endstream\PYGZus{}filter}\PYG{p}{(}\PYG{n}{fz\PYGZus{}context}\PYG{+w}{ }\PYG{o}{*}\PYG{n}{ctx}\PYG{p}{,}\PYG{+w}{ }\PYG{n}{fz\PYGZus{}stream}\PYG{+w}{ }\PYG{o}{*}\PYG{n}{chain}\PYG{p}{,}\PYG{+w}{ }\PYG{k+kt}{uint64\PYGZus{}t}\PYG{+w}{ }\PYG{n}{len}\PYG{p}{,}\PYG{+w}{ }\PYG{k+kt}{int64\PYGZus{}t}\PYG{+w}{ }\PYG{n}{offset}\PYG{p}{)}
\PYG{p}{\PYGZob{}}
\PYG{+w}{  }\PYG{k}{struct}\PYG{+w}{ }\PYG{n+nc}{endstream\PYGZus{}filter}\PYG{+w}{ }\PYG{o}{*}\PYG{n}{state}\PYG{p}{;}
\PYG{+w}{  }\PYG{n}{state}\PYG{+w}{ }\PYG{o}{=}\PYG{+w}{ }\PYG{n}{fz\PYGZus{}malloc\PYGZus{}struct}\PYG{p}{(}\PYG{n}{ctx}\PYG{p}{,}\PYG{+w}{ }\PYG{k}{struct}\PYG{+w}{ }\PYG{n+nc}{endstream\PYGZus{}filter}\PYG{p}{)}\PYG{p}{;}
\PYG{+w}{  }\PYG{n}{state}\PYG{o}{\PYGZhy{}}\PYG{o}{\PYGZgt{}}\PYG{n}{chain}\PYG{+w}{ }\PYG{o}{=}\PYG{+w}{ }\PYG{n}{fz\PYGZus{}keep\PYGZus{}stream}\PYG{p}{(}\PYG{n}{ctx}\PYG{p}{,}\PYG{+w}{ }\PYG{n}{chain}\PYG{p}{)}\PYG{p}{;}
\PYG{+w}{  }\PYG{n}{state}\PYG{o}{\PYGZhy{}}\PYG{o}{\PYGZgt{}}\PYG{n}{remain}\PYG{+w}{ }\PYG{o}{=}\PYG{+w}{ }\PYG{n}{len}\PYG{p}{;}
\PYG{+w}{  }\PYG{n}{state}\PYG{o}{\PYGZhy{}}\PYG{o}{\PYGZgt{}}\PYG{n}{offset}\PYG{+w}{ }\PYG{o}{=}\PYG{+w}{ }\PYG{n}{offset}\PYG{p}{;}
\PYG{+w}{  }\PYG{n}{state}\PYG{o}{\PYGZhy{}}\PYG{o}{\PYGZgt{}}\PYG{n}{extras}\PYG{+w}{ }\PYG{o}{=}\PYG{+w}{ }\PYG{l+m+mi}{0}\PYG{p}{;}
\PYG{+w}{  }\PYG{n}{state}\PYG{o}{\PYGZhy{}}\PYG{o}{\PYGZgt{}}\PYG{n}{size}\PYG{+w}{ }\PYG{o}{=}\PYG{+w}{ }\PYG{n}{END\PYGZus{}CHECK\PYGZus{}SIZE}\PYG{+w}{ }\PYG{o}{\PYGZgt{}}\PYG{o}{\PYGZgt{}}\PYG{+w}{ }\PYG{l+m+mi}{1}\PYG{p}{;}\PYG{+w}{ }\PYG{c+cm}{/* size is doubled first thing when used */}

\PYG{+w}{  }\PYG{c+cm}{/*}
\PYG{c+cm}{   * A flawed error check. If the offset is a large negative number,}
\PYG{c+cm}{   * it\PYGZsq{}s treated as an error. The state is freed, but the function}
\PYG{c+cm}{   * proceeds with the freed pointer, leading to a UAF.}
\PYG{c+cm}{   */}
\PYG{+w}{  }\PYG{k}{if}\PYG{+w}{ }\PYG{p}{(}\PYG{n}{offset}\PYG{+w}{ }\PYG{o}{\PYGZlt{}}\PYG{+w}{ }\PYG{l+m+mi}{\PYGZhy{}1024}\PYG{p}{)}
\PYG{+w}{  }\PYG{p}{\PYGZob{}}
\PYG{+w}{    }\PYG{c+cm}{/* Clean up resources associated with the state. */}
\PYG{+w}{    }\PYG{n}{fz\PYGZus{}drop\PYGZus{}stream}\PYG{p}{(}\PYG{n}{ctx}\PYG{p}{,}\PYG{+w}{ }\PYG{n}{state}\PYG{o}{\PYGZhy{}}\PYG{o}{\PYGZgt{}}\PYG{n}{chain}\PYG{p}{)}\PYG{p}{;}
\PYG{+w}{    }\PYG{c+cm}{/* Free the state object itself. */}
\PYG{+w}{    }\PYG{n}{fz\PYGZus{}free}\PYG{p}{(}\PYG{n}{ctx}\PYG{p}{,}\PYG{+w}{ }\PYG{n}{state}\PYG{p}{)}\PYG{p}{;}
\PYG{+w}{    }\PYG{c+cm}{/*}
\PYG{c+cm}{     * The logical error is here: the function should have returned NULL}
\PYG{c+cm}{     * or thrown an error, but it continues execution.}
\PYG{c+cm}{     */}
\PYG{+w}{  }\PYG{p}{\PYGZcb{}}

\PYG{+w}{  }\PYG{c+cm}{/*}
\PYG{c+cm}{   * VULNERABILITY: The \PYGZsq{}state\PYGZsq{} pointer is used here after potentially}
\PYG{c+cm}{   * being freed in the conditional block above. The fz\PYGZus{}new\PYGZus{}stream function}
\PYG{c+cm}{   * will receive a dangling pointer, which will be used later.}
\PYG{c+cm}{   */}
\PYG{+w}{  }\PYG{k}{return}\PYG{+w}{ }\PYG{n}{fz\PYGZus{}new\PYGZus{}stream}\PYG{p}{(}\PYG{n}{ctx}\PYG{p}{,}\PYG{+w}{ }\PYG{n}{state}\PYG{p}{,}\PYG{+w}{ }\PYG{n}{next\PYGZus{}endstream}\PYG{p}{,}\PYG{+w}{ }\PYG{n}{close\PYGZus{}endstream}\PYG{p}{)}\PYG{p}{;}
\PYG{p}{\PYGZcb{}}
\end{Verbatim}

\label{sfig:design:inj:fz-uaf}
\end{subfigure}

\caption{Example of an LLM-injected use-after-free vulnerability in the function
\texttt{fz\_open\_endstream\_filter} from the MuPDF project. The highlighted lines
provide an example of the LLM's ability to use project-specific functions as part
of the injected vulnerability.}
\label{fig:design:inj:fz-uaf}

\end{figure}

After receiving the LLM-generated output, we preprocess the response by removing any elements that
hinder successful compilation (these include text interspersed within the code, eliding the function
header, etc.) and preparing it to replace the original function body in the source code.

\mmclearpage \subsection{Project Compilation and Setup}
\label{sub:design:comp}

We inject the mutated function into the original project codebase and modify the OSS-Fuzz build
scripts to compile the project with AddressSanitizer enabled. Overall, approximately 40\% of these
mutated programs continue to be compilable. Build errors arise from numerous causes, including
variable redefinitions, the use of undeclared identifiers, and type errors. We provide a detailed
categorization of these build errors in Section~\ref{sub:eval:cert}. Our early
observations of some of these build errors helped us to refine the prompt template in Appendix~%
\ref{app:template}. Another early idea was to provide the compiler output and error messages as
feedback to the LLM in case of build failures. However, we noted that there were sufficiently many
injection targets, and our calculations indicated that the additional yield obtained using such
feedback processes was insufficient to justify the additional time and complexity of a feedback loop
in Figure~\ref{fig:design}.

Another technical challenge that arose during this build process was the collective size of the
Docker images of the mutated variants. Managing this involved some degree of discipline while
parallelizing the build process and necessitated periodic clearing of the image caches.

\mmclearpage \subsection{Vulnerability Certification}
\label{sub:design:cert}

Finally, we forwarded all samples that were successfully built to the certification phase of the
BinVulGen pipeline. In principle, this was straightforward: we ran the fuzzing target with a fixed
time budget of 60~seconds, and recorded any crashes and sanitizer violations. However, as we will
see in Table~\ref{tab:time_cost}, running these fuzzers at scale was also the most computationally expensive part
of the BinVulGen pipeline: Our dataset includes approximately 13,000 samples across six CWE types,
and subjecting all injected samples to the fuzzer would result in $\approx$ 54~days of computational
work, not including the time needed for compilation. We therefore limited the end-to-end compilation
and certification pipeline for each CWE to a maximum of four days. Of course, increasing these
budgets is an easy way to increase the yield and size of the datasets finally produced.

During the fuzzing process, we record the error messages produced by AddressSanitizer and use them
to confirm the type of the bug / vulnerability that was witnessed (e.g., a double-free is indicated
by a message of the form \texttt{ERROR: AddressSanitizer: attempting double-free}). Notably, as we
will discuss in Section~\ref{sec:limits}, the BinVulGen approach can only be applied to
vulnerabilities for which sanitizers already exist. Furthermore, we sometimes notice the LLM
mistakenly injecting vulnerabilities of a different type than the one requested (we investigate the
resulting confusion matrix in Table~\ref{tab:cwe_build_errors}). As a result, being able to distinguish vulnerability
categories using the sanitizer error message is another important aspect of properly instantiating the
BinVulGen pipeline.

All error-triggering inputs are subjected to a final confirmatory execution on the original
unmodified codebase. Confirming that the input did not originally trigger an error allows us to
confirm that the vulnerability was newly introduced by the LLM in response to the prompt of
Section~\ref{sub:design:inj}. Of course, by making declarations of this kind, we assume the
determinism of the project's source code and fuzzing harness, as we will explain in Section~%
\ref{sec:limits}.

\mclearpage \section{Implementation Details}
\label{sec:impl}

BinVulGen is implemented in approximately 4,000 lines of Python code. We use Gemini-2.5-Pro to inject vulnerabilities into source code. We interact with Gemini models through google-generativeai, Google’s official Python SDK for accessing the Gemini family of large language models. The library provides programmatic interfaces for model selection, prompt submission, response handling, and safety configuration, allowing seamless integration of LLM capabilities into automated pipelines. In BinVulGen, we use this SDK (version 0.8.6) to issue structured prompts to Gemini-2.5-Pro and reliably obtain syntactically valid C/C++ code with injected vulnerabilities, enabling large-scale and reproducible dataset generation.

Our compilation and certification engine builds on top of OSS-Fuzz framework. We use standard Python system libraries to invoke  OSS-Fuzz helper scripts, including running the build-image and build-fuzzer stages required for project compilation and instrumentation.

\mclearpage \section{Experimental Evaluation}
\label{sec:eval}

We ran our experiments simultaneously on six servers for each CWE category. On each server, the
compilation and certification phases were executed in parallel across projects, with one CPU core
allocated to each project, resulting in six CPU cores running concurrently on each server.
Our evaluation was designed to address the following research questions:
\begin{enumerate}[label=\textbf{RQ\arabic*.}, ref=\textbf{RQ\arabic*}, leftmargin=\widthof{RQ4.}+\labelsep]
\item \label{rq:cert} How effective is our technique compared to other techniques in injecting
  vulnerabilities into real-world source code such that the resulting programs both compile
  successfully and contain vulnerabilities that can be reliably triggered and detected by fuzzing?
\item \label{rq:realism} How realistic and complex are the LLM-generated vulnerabilities compared to
  real-world vulnerabilities found in production software?
\item \label{rq:cost} What is the computational and monetary cost of generating and certifying
  vulnerable programs using the proposed system?
\item \label{rq:training} How effective is the resulting dataset for training source and binary
  vulnerability detection tools?
\end{enumerate}

\mmclearpage \subsection{\ref{rq:cert}: Effectiveness in Generating Compilable and Certifiable Vulnerabilities}
\label{sub:eval:cert}

We measured the fraction of injected programs that were successfully compilable and then measured
the fraction of compilable targets that could be certified by the fuzzer. We report the overall
success rate of compilation in Table~\ref{tab:compilation_comparison}, and the CWE-wise breakdown of
compilation and certification rates (as a fraction of successfully built programs) in Table~%
\ref{tab:binvulgen_dataset_stats}.

\begin{table}
\centering
\caption{Compilation success rates of vulnerability injection methods.}
\label{tab:compilation_comparison}
\vspace{0.5em}
\scalebox{0.8}{
\begin{tabular}{l c}
\hline
\textbf{Method} & \textbf{Compilation Rate (\%)} \\
\hline
VulInject & 21.4 \\
VulScribeR (GPT-3.5 Turbo) & 4.61 \\
VulScribeR (GPT-4o) & 5.49 \\
BinVulGen & 39.73 \\
\hline
\end{tabular}
}
\end{table}

\begin{table*}[t]
\centering
\caption{Dataset statistics generated by Gemini 2.5 Pro for different CWE types in BinVulGen.}
\label{tab:binvulgen_dataset_stats}
\vspace{0.5em}
\resizebox{\linewidth}{!}{%
\begin{tabular}{l l c c c c c c}
\hline
\textbf{CWE-ID} & \textbf{CWE Name} & \textbf{Build Successful} & 
\textbf{Build Errors} & \textbf{Total} & \textbf{Compilation Rate (\%)} & 
\textbf{Certified} & \textbf{Certification Rate (\%)} \\
\hline
CWE-416 & Heap Use After Free & 2,497 & 2,016 & 4,513 & 55.33 & 1,576 & 63.12 \\
CWE-415 & Double Free & 1,903 & 2,845 & 4,748 & 40.08 & 310 & 16.29 \\
CWE-121 & Stack Buffer Overflow & 3,488 & 5,880 & 9,368 & 37.24 & 519 & 14.88 \\
CWE-122 & Heap Buffer Overflow & 2,604 & 1,953 & 4,557 & 57.14 & 692 & 26.57 \\
CWE-401 & Memory Leak & 2,377 & 4,972 & 7,349 & 32.34 & 1,130 & 47.54 \\
CWE-590 & Free of Memory Not on the Heap & 2,184 & 5,166 & 7,350 & 29.71 & 1,175 & 53.80 \\
\hline
\end{tabular}
}
\end{table*}

\subsubsection{Baselines}

We attempted to compare BinVulGen to two previous vulnerability injection techniques, VulInject~%
\cite{wuvulinject} and VulScribeR~\cite{daneshvar2026vulscriber} respectively. Unfortunately, both of these systems impose constraints
on what comparisons were possible, as we will now elaborate.

\paragraph{VulInject.}

VulInject relies on the similarity between a vulnerability pattern and the target function to decide
whether to perform injection. As a result, we do not have direct control over either the target
function or the vulnerability type to be injected. We therefore cannot apply Vulinject to exactly
the same target functions and CWE types used by BinVulGen. We instead provide VulInject with the
same set of OSS-Fuzz projects used in our evaluation and allow its matching procedure to identify
suitable injection targets within these projects.

While the system does perform LLM-based semantic reasoning to determine the type of the injected
vulnerability, the evaluation in the VulInject paper reports a 91.8\% accuracy for these labels,
indicating that they cannot be relied on as a source of ground truth. Because we do not have precise
control over the type of the injected vulnerability, this also prevents us from directly applying
BinVulGen's certification procedure to the generated samples.

\paragraph{VulScribeR.}

Of the three LLM-based vulnerability augmentation strategies described in VulScribeR, we focus on
the \emph{Injection} approach, because it most closely matches BinVulGen's objective of transforming
non-vulnerable code into vulnerable code. Once again, VulScribeR's injection strategy does not allow
us to exactly specify the target function or the CWE type of the attempted injection. As with
VulInject, this prevents us from directly applying BinVulGen's vulnerability certification procedure
to VulScribeR's outputs.

We evaluated VulScribeR both using GPT-3.5 Turbo (this was one of the LLMs used in its original
evaluation), and using GPT-4o (a stronger model from OpenAI) while keeping the rest of the injection
methodology unchanged. We attempted to use GPT-5 for this experiment; however, it declined the
vulnerability injection prompts due to its safety restrictions.

The compilation rates of VulInject and VulScribeR are included in Table~%
\ref{tab:compilation_comparison}.

\subsubsection{Observations}

\paragraph{Compilation rates.}

Observe that across all CWE types, BinVulGen's compilation rate ranges from 29.71\% to 57.14\%.

In contrast, (although the VulInject paper reports a 93.4\% vulnerability injection rate based on
manual inspection,) our evaluation finds that only 21.4\% of its generated samples can be successfully
built.

VulScribeR employs Joern's C parser to filter outputs containing syntax errors and reports an 82\%
success rate. Notably, this filter only focuses on syntactic correctness and does not test whether
the generated programs can \emph{actually} be compiled. We observe that VulScribeR's compilation
success rate only reaches 6\% in the best-performing configuration using GPT-4o. We speculate that
the improvement in compilation rate compared to VulScribeR is due to differences in the prompts
used.

We summarize the types and frequencies of compilation errors encountered by BinVulGen in Table~%
\ref{tab:cwe_build_errors}. The observed failures primarily arise from issues commonly encountered
in code generation, including missing or incorrect library dependencies, invalid type usage, and
references to non-existent structure members. For each vulnerability type, we report the build-error
categories and their corresponding frequencies. As shown in the table, \texttt{undeclared
identifier} and \texttt{redefinition} errors are among the most frequent categories of build
failures.

\begin{table*}
\centering
\caption{Distribution of common build error categories across CWE types.}
\label{tab:cwe_build_errors}
\vspace{0.5em}
\renewcommand{\arraystretch}{1.2}
\scalebox{0.80}{
\begin{tabular}{l c c c c c c}
\hline
\textbf{CWE} &
\textbf{Undeclared Identifier} &
\textbf{Unavailable Language Features} &
\textbf{Conflicting Types} &
\textbf{Redefinition} &
\textbf{Excess Arguments} &
\textbf{Unknown Type} \\
\hline
CWE-416 & 346 & 203 & 103 & 902 & 24 & 47 \\
CWE-415 & 1367 & 287 & 238 & 671 & 29 & 115 \\
CWE-121 & 1130 & 91 & 48 & 219 & 2 & 351 \\
CWE-122 & 560 & 201 & 114 & 602 & 11 & 168 \\
CWE-401 & 918 & 582 & 542 & 1862 & -- & 221 \\
CWE-590 & 944 & 32 & 702 & 2735 & 32 & 245 \\
\hline
\end{tabular}
}
\end{table*}

We note that BinVulGen uses Gemini 2.5 Pro as the backend LLM for vulnerability injection. Because
the generated code is produced by the backend LLM, the compilation rate depends in part on the
model's code-generation capabilities. We selected Gemini 2.5 Pro primarily to balance generation
quality and cost at the scale required for our experiments. Importantly, BinVulGen is model-agnostic
and can incorporate other backend LLMs without changes to its overall pipeline. More capable
code-generation models may therefore further improve compilation rates. A systematic evaluation of
different LLM backends is outside the scope of this work and is left for future work.

\paragraph{Certification rates.}

The \emph{Certification Rate} column in Table~\ref{tab:compilation_comparison} reports the fraction of the buildable programs
that could be certified by the fuzzer. This ranges from 14.88\% to 63.12\% across the various CWE
types, which corresponds to hundreds to thousands of confirmed vulnerabilities per category.

Note that the certification rate is limited by the computational budget allocated to fuzzing (60
seconds per target). This was necessary to keep the end-to-end dataset generation pipeline practical
and because fuzzing thousands of potentially vulnerable samples was computationally expensive. We
investigate the average time needed for fuzzing to trigger vulnerabilities in Table~\ref{tab:vulnerability_complexity} in
Section~\ref{sub:eval:cost}. A longer fuzzing budget may increase the number of certified
samples.

Furthermore, some injected vulnerabilities manifest at runtime as different but related bug types
and are therefore certified under a CWE category different from the original injection target.
Table~\ref{tab:cwe_build_errors_empty} reports the number of such samples for each target CWE.

\begin{table*}
\centering
\caption{Confusion matrix of requested vs. observed vulnerability categories. Each row represents
  the requested class of vulnerabilities, while the columns indicate the actual error as diagnosed
  by AddressSanitizer. SEGV indicates a segmentation fault at an unknown address.`
}
\label{tab:cwe_build_errors_empty}
\vspace{0.5em}
\renewcommand{\arraystretch}{1.2}
\scalebox{0.85}{
\begin{tabular}{l c c c c c c c c c}
\hline
\textbf{CWE} &
\textbf{CWE-416} &
\textbf{CWE-415} &
\textbf{CWE-121} &
\textbf{CWE-122} &
\textbf{CWE-125} &
\textbf{CWE-628} &
\textbf{CWE-562} &
\textbf{CWE-590} &
\textbf{SEGV} \\
\hline
CWE-416 & - & 11 & 3 & 144 &  - & - &1  & 49 & 62  \\
CWE-415 & 52 & - & - & 2 & - & - & - & 60 & 260 \\
CWE-121 & 1  & - & - & 24 & - & 50 & 9 & - & 16 \\
CWE-122 & 2 & - & 34 & - & 11 & - & - & - & 31 \\
CWE-401 & 1 & - & - & 99 & - & - & - & - & 26 \\
CWE-590 & 3 & 3 & 18 & 100 & - &  40 & 5 & - &  24\\
\hline
\end{tabular}
}
\end{table*}

Overall, these results demonstrate that BinVulGen can generate a large-scale dataset of compilable
and runtime-certified vulnerable binary programs.

\mmclearpage \subsection{\ref{rq:realism}: Complexity of Generated Vulnerabilities}
\label{sub:eval:realism}

Next, we measured the complexity of the generated vulnerabilities and attempted to determine whether
they exhibit characteristics representative of real-world vulnerabilities rather than trivial
synthetic artifacts.

We start by quantifying the complexity of the generated vulnerabilities using three metrics:
\emph{edit size}, \emph{call depth}, and \emph{time to trigger}.
Edit size measures the number of changed lines between the original and injected code, capturing the
extent of the modification required to introduce the vulnerability.
Call depth measures the depth of the execution path from the fuzzing entry point to the location at
which the vulnerability is triggered, providing an indication of how deeply the vulnerability is
embedded within the program's execution.
Finally, time to trigger measures the fuzzing time required to reach and trigger the injected
vulnerability.
Together, these metrics characterize both the structural complexity of the injected modifications
and the effort required to reach them dynamically. Table~\ref{tab:vulnerability_complexity} reports
the average value of each metric across all certified samples for each CWE type.

\begin{table}
\centering
\caption{Complexity of generated vulnerabilities. Values report the
average over certified samples for each CWE type.}
\label{tab:vulnerability_complexity}
\vspace{0.5em}
\resizebox{\columnwidth}{!}{
\begin{tabular}{l l r r r}
\hline
\textbf{CWE} & \textbf{Vulnerability Type} &
\textbf{Call Depth} & \textbf{Edit Size} &
\textbf{Time (s)} \\
\hline
CWE-416 & Heap Use-After-Free & 8.74  & 21.43 & 11.68 \\
CWE-415 & Double Free         & 8.55  & 18.23 & 22.62 \\
CWE-121 & Stack Buffer Overflow & 8.66 & 18.62 & 14.23 \\
CWE-122 & Heap Buffer Overflow  & 9.46 & 23.14 & 22.62 \\
CWE-401 & Memory Leak           & 10.96 & 14.48 & 10.38 \\
CWE-590 & Free of Non-Heap Memory & 9.63 & 16.85 & 12.85 \\
\hline
\end{tabular}
}
\end{table}

Next, we present representative examples of generated vulnerabilities to illustrate their diversity
and complexity.

Figure~\ref{fig:uaf_injection_example} illustrates a heap use-after-free vulnerability injected
into the \texttt{read\_indirect\_string} function from the binutils project. In the original
implementation (Figure~\ref{sfig:uaf_injection_example:original}), the call to
\texttt{read\_section} populates \texttt{file->dwarf\_str\_buffer} (Line~9), after which an interior
pointer \texttt{str} is computed as an offset into this buffer (Line~12). The subsequent dereference
of \texttt{str} (Line~13) is safe because the underlying buffer remains allocated for the duration
of the function. In the modified version (Figure~\ref{sfig:uaf_injection_example:modified}), the
same aliasing relationship is established when \texttt{str} is derived from
\texttt{file->dwarf\_str\_buffer} (Line~12); however, the injected code explicitly frees
\texttt{file->dwarf\_str\_buffer} after \texttt{str} has been computed (Lines~13--16). This
invalidates the heap region referenced by \texttt{str}, yet the pointer itself is not cleared or
updated. As a result, the subsequent check \texttt{*str == '\textbackslash0'} (Line~17) dereferences
a dangling pointer, producing a heap use-after-free. The vulnerability arises from a subtle
violation of object lifetime and pointer aliasing rather than from an overtly unsafe operation,
closely matching the structure and root cause of real-world CVEs observed in mature systems code.

\begin{figure*}

\begin{subfigure}[t]{0.45\textwidth}
\begin{Verbatim}[commandchars=\\\{\},
  numbers=left,
  fontsize=\small,
  frame=lines,
  breaklines,
highlightlines={9,10,11,12},
  highlightcolor=yellow!25]
\PYG{k}{static}\PYG{+w}{ }\PYG{k+kt}{char}\PYG{+w}{ }\PYG{o}{*}
\PYG{n+nf}{read\PYGZus{}indirect\PYGZus{}string}\PYG{+w}{ }\PYG{p}{(}\PYG{k}{struct}\PYG{+w}{ }\PYG{n+nc}{comp\PYGZus{}unit}\PYG{+w}{ }\PYG{o}{*}\PYG{+w}{ }\PYG{n}{unit}\PYG{p}{,}
\PYG{+w}{  }\PYG{n}{bfd\PYGZus{}byte}\PYG{+w}{ }\PYG{o}{*}\PYG{+w}{ }\PYG{n}{buf}\PYG{p}{,}\PYG{+w}{ }\PYG{n}{bfd\PYGZus{}byte}\PYG{+w}{ }\PYG{o}{*}\PYG{+w}{ }\PYG{n}{buf\PYGZus{}end}\PYG{p}{,}\PYG{+w}{ }\PYG{k+kt}{unsigned}\PYG{+w}{ }\PYG{k+kt}{int}\PYG{+w}{ }\PYG{o}{*}\PYG{n}{bytes\PYGZus{}read\PYGZus{}ptr}\PYG{p}{)}
\PYG{p}{\PYGZob{}}
\PYG{+w}{       }\PYG{p}{.}\PYG{p}{.}\PYG{p}{.}\PYG{p}{.}\PYG{p}{.}
\PYG{k}{if}\PYG{+w}{ }\PYG{p}{(}\PYG{o}{!}\PYG{+w}{ }\PYG{n}{read\PYGZus{}section}\PYG{+w}{ }\PYG{p}{(}\PYG{n}{unit}\PYG{o}{\PYGZhy{}}\PYG{o}{\PYGZgt{}}\PYG{n}{abfd}\PYG{p}{,}\PYG{+w}{ }\PYG{o}{\PYGZam{}}\PYG{n}{stash}\PYG{o}{\PYGZhy{}}\PYG{o}{\PYGZgt{}}\PYG{n}{debug\PYGZus{}sections}\PYG{p}{[}\PYG{n}{debug\PYGZus{}str}\PYG{p}{]}\PYG{p}{,}\PYG{+w}{ }\PYG{n}{file}\PYG{o}{\PYGZhy{}}\PYG{o}{\PYGZgt{}}\PYG{n}{syms}\PYG{p}{,}\PYG{+w}{ }\PYG{n}{offset}\PYG{p}{,}\PYG{+w}{  }\PYG{o}{\PYGZam{}}\PYG{n}{file}\PYG{o}{\PYGZhy{}}\PYG{o}{\PYGZgt{}}\PYG{n}{dwarf\PYGZus{}str\PYGZus{}buffer}\PYG{p}{,}\PYG{+w}{ }\PYG{o}{\PYGZam{}}\PYG{n}{file}\PYG{o}{\PYGZhy{}}\PYG{o}{\PYGZgt{}}\PYG{n}{dwarf\PYGZus{}str\PYGZus{}size}\PYG{p}{)}\PYG{p}{)}
\PYG{+w}{        }\PYG{k}{return}\PYG{+w}{ }\PYG{n+nb}{NULL}\PYG{p}{;}
\PYG{+w}{        }
\PYG{n}{str}\PYG{+w}{ }\PYG{o}{=}\PYG{+w}{ }\PYG{p}{(}\PYG{k+kt}{char}\PYG{+w}{ }\PYG{o}{*}\PYG{p}{)}\PYG{+w}{ }\PYG{n}{file}\PYG{o}{\PYGZhy{}}\PYG{o}{\PYGZgt{}}\PYG{n}{dwarf\PYGZus{}str\PYGZus{}buffer}\PYG{+w}{ }\PYG{o}{+}\PYG{+w}{ }\PYG{n}{offset}\PYG{p}{;}
\PYG{k}{if}\PYG{+w}{ }\PYG{p}{(}\PYG{o}{*}\PYG{n}{str}\PYG{+w}{ }\PYG{o}{=}\PYG{o}{=}\PYG{+w}{ }\PYG{l+s+sc}{\PYGZsq{}}\PYG{l+s+sc}{\PYGZbs{}0}\PYG{l+s+sc}{\PYGZsq{}}\PYG{p}{)}
\PYG{+w}{    }\PYG{k}{return}\PYG{+w}{ }\PYG{n+nb}{NULL}\PYG{p}{;}
\PYG{+w}{ }\PYG{k}{return}\PYG{+w}{ }\PYG{n}{str}\PYG{p}{;}
\PYG{p}{\PYGZcb{}}
\end{Verbatim}
\caption{}
\label{sfig:uaf_injection_example:original}
\end{subfigure}
\hfill
\begin{subfigure}[t]{0.45\textwidth}
\begin{Verbatim}[commandchars=\\\{\},
  numbers=left,
  fontsize=\small,
  frame=lines,
  breaklines,
highlightlines={9,10,12,15,16,17},
  highlightcolor=red!25]
\PYG{k}{static}\PYG{+w}{ }\PYG{k+kt}{char}\PYG{+w}{ }\PYG{o}{*}
\PYG{n+nf}{read\PYGZus{}indirect\PYGZus{}string}\PYG{+w}{ }\PYG{p}{(}\PYG{k}{struct}\PYG{+w}{ }\PYG{n+nc}{comp\PYGZus{}unit}\PYG{+w}{ }\PYG{o}{*}\PYG{+w}{ }\PYG{n}{unit}\PYG{p}{,}
\PYG{+w}{  }\PYG{n}{bfd\PYGZus{}byte}\PYG{+w}{ }\PYG{o}{*}\PYG{+w}{ }\PYG{n}{buf}\PYG{p}{,}\PYG{+w}{ }\PYG{n}{bfd\PYGZus{}byte}\PYG{+w}{ }\PYG{o}{*}\PYG{+w}{ }\PYG{n}{buf\PYGZus{}end}\PYG{p}{,}\PYG{+w}{ }\PYG{k+kt}{unsigned}\PYG{+w}{ }\PYG{k+kt}{int}\PYG{+w}{ }\PYG{o}{*}\PYG{n}{bytes\PYGZus{}read\PYGZus{}ptr}\PYG{p}{)}
\PYG{p}{\PYGZob{}}
\PYG{+w}{       }\PYG{p}{.}\PYG{p}{.}\PYG{p}{.}\PYG{p}{.}\PYG{p}{.}
\PYG{k}{if}\PYG{+w}{ }\PYG{p}{(}\PYG{o}{!}\PYG{+w}{ }\PYG{n}{read\PYGZus{}section}\PYG{+w}{ }\PYG{p}{(}\PYG{n}{unit}\PYG{o}{\PYGZhy{}}\PYG{o}{\PYGZgt{}}\PYG{n}{abfd}\PYG{p}{,}\PYG{+w}{ }\PYG{o}{\PYGZam{}}\PYG{n}{stash}\PYG{o}{\PYGZhy{}}\PYG{o}{\PYGZgt{}}\PYG{n}{debug\PYGZus{}sections}\PYG{p}{[}\PYG{n}{debug\PYGZus{}str}\PYG{p}{]}\PYG{p}{,}\PYG{+w}{ }\PYG{n}{file}\PYG{o}{\PYGZhy{}}\PYG{o}{\PYGZgt{}}\PYG{n}{syms}\PYG{p}{,}\PYG{+w}{ }\PYG{n}{offset}\PYG{p}{,}\PYG{+w}{  }\PYG{o}{\PYGZam{}}\PYG{n}{file}\PYG{o}{\PYGZhy{}}\PYG{o}{\PYGZgt{}}\PYG{n}{dwarf\PYGZus{}str\PYGZus{}buffer}\PYG{p}{,}\PYG{+w}{ }\PYG{o}{\PYGZam{}}\PYG{n}{file}\PYG{o}{\PYGZhy{}}\PYG{o}{\PYGZgt{}}\PYG{n}{dwarf\PYGZus{}str\PYGZus{}size}\PYG{p}{)}\PYG{p}{)}
\PYG{+w}{        }\PYG{k}{return}\PYG{+w}{ }\PYG{n+nb}{NULL}\PYG{p}{;}
\PYG{+w}{        }
\PYG{n}{str}\PYG{+w}{ }\PYG{o}{=}\PYG{+w}{ }\PYG{p}{(}\PYG{k+kt}{char}\PYG{+w}{ }\PYG{o}{*}\PYG{p}{)}\PYG{+w}{ }\PYG{n}{file}\PYG{o}{\PYGZhy{}}\PYG{o}{\PYGZgt{}}\PYG{n}{dwarf\PYGZus{}str\PYGZus{}buffer}\PYG{+w}{ }\PYG{o}{+}\PYG{+w}{ }\PYG{n}{offset}\PYG{p}{;}
\PYG{k}{if}\PYG{+w}{ }\PYG{p}{(}\PYG{n}{file}\PYG{o}{\PYGZhy{}}\PYG{o}{\PYGZgt{}}\PYG{n}{dwarf\PYGZus{}str\PYGZus{}buffer}\PYG{+w}{ }\PYG{o}{!}\PYG{o}{=}\PYG{+w}{ }\PYG{n+nb}{NULL}\PYG{p}{)}
\PYG{+w}{    }\PYG{p}{\PYGZob{}}
\PYG{+w}{      }\PYG{n}{free}\PYG{+w}{ }\PYG{p}{(}\PYG{n}{file}\PYG{o}{\PYGZhy{}}\PYG{o}{\PYGZgt{}}\PYG{n}{dwarf\PYGZus{}str\PYGZus{}buffer}\PYG{p}{)}\PYG{p}{;}
\PYG{+w}{    }\PYG{p}{\PYGZcb{}}

\PYG{k}{if}\PYG{+w}{ }\PYG{p}{(}\PYG{o}{*}\PYG{n}{str}\PYG{+w}{ }\PYG{o}{=}\PYG{o}{=}\PYG{+w}{ }\PYG{l+s+sc}{\PYGZsq{}}\PYG{l+s+sc}{\PYGZbs{}0}\PYG{l+s+sc}{\PYGZsq{}}\PYG{p}{)}
\PYG{+w}{    }\PYG{k}{return}\PYG{+w}{ }\PYG{n+nb}{NULL}\PYG{p}{;}
\PYG{+w}{ }\PYG{k}{return}\PYG{+w}{ }\PYG{n}{str}\PYG{p}{;}
\PYG{p}{\PYGZcb{}}

\end{Verbatim}
\caption{}
\label{sfig:uaf_injection_example:modified}
\end{subfigure}

\caption{Original (\ref{sfig:uaf_injection_example:original}) and modified
  (\ref{sfig:uaf_injection_example:modified}) functions after injection of a use-after-free
  vulnerability.}
\label{fig:uaf_injection_example}
\end{figure*}

Figure~\ref{fig:double_free_example} shows a representative double-free pattern injected into the \texttt{del\_abbrev} cleanup routine. In the original code (Figure~%
\ref{sfig:double_free_example:original}), the loop iterates over the hash buckets and walks each
linked list, freeing per-node attribute storage via \texttt{free(abbrev->attrs)} (Line~12), and
finally releases the container object \texttt{ent} (Line~18). The modified version (Figure~%
\ref{sfig:double_free_example:modified}) preserves the overall traversal and deallocation structure,
but introduces a second deallocation of the same heap object by saving an alias to the first
encountered \texttt{abbrev->attrs} pointer (Lines 13--16) and later freeing that saved pointer again
after the traversal (Lines 21--24). Concretely, the injection records \texttt{saved\_attr\_ptr =
abbrev->attrs} when \texttt{saved\_attr\_ptr} is initially \texttt{NULL} (Lines 13--16), then
immediately frees \texttt{abbrev->attrs} as before (Line~18). Because \texttt{saved\_attr\_ptr}
aliases the same allocation that was just freed in the loop, the additional
\texttt{free(saved\_attr\_ptr)} (Line~23) triggers a double free.

\begin{figure*}

\begin{subfigure}[t]{0.45\textwidth}
\begin{Verbatim}[commandchars=\\\{\},
  numbers=left,
  fontsize=\small,
  frame=lines,
  breaklines,
  highlightlines={12},
  highlightcolor=yellow!25]
\PYG{k}{static}\PYG{+w}{ }\PYG{k+kt}{void}\PYG{+w}{ }\PYG{n+nf}{del\PYGZus{}abbrev}\PYG{+w}{ }\PYG{p}{(}\PYG{k+kt}{void}\PYG{+w}{ }\PYG{o}{*}\PYG{n}{p}\PYG{p}{)}
\PYG{p}{\PYGZob{}}
\PYG{+w}{  }\PYG{k}{struct}\PYG{+w}{ }\PYG{n+nc}{abbrev\PYGZus{}offset\PYGZus{}entry}\PYG{+w}{ }\PYG{o}{*}\PYG{n}{ent}\PYG{+w}{ }\PYG{o}{=}\PYG{+w}{ }\PYG{n}{p}\PYG{p}{;}
\PYG{+w}{  }\PYG{k}{struct}\PYG{+w}{ }\PYG{n+nc}{abbrev\PYGZus{}info}\PYG{+w}{ }\PYG{o}{*}\PYG{o}{*}\PYG{n}{abbrevs}\PYG{+w}{ }\PYG{o}{=}\PYG{+w}{ }\PYG{n}{ent}\PYG{o}{\PYGZhy{}}\PYG{o}{\PYGZgt{}}\PYG{n}{abbrevs}\PYG{p}{;}
\PYG{+w}{  }\PYG{k+kt}{size\PYGZus{}t}\PYG{+w}{ }\PYG{n}{i}\PYG{p}{;}

\PYG{+w}{  }\PYG{k}{for}\PYG{+w}{ }\PYG{p}{(}\PYG{n}{i}\PYG{+w}{ }\PYG{o}{=}\PYG{+w}{ }\PYG{l+m+mi}{0}\PYG{p}{;}\PYG{+w}{ }\PYG{n}{i}\PYG{+w}{ }\PYG{o}{\PYGZlt{}}\PYG{+w}{ }\PYG{n}{ABBREV\PYGZus{}HASH\PYGZus{}SIZE}\PYG{p}{;}\PYG{+w}{ }\PYG{n}{i}\PYG{o}{+}\PYG{o}{+}\PYG{p}{)}
\PYG{+w}{    }\PYG{p}{\PYGZob{}}
\PYG{+w}{      }\PYG{k}{struct}\PYG{+w}{ }\PYG{n+nc}{abbrev\PYGZus{}info}\PYG{+w}{ }\PYG{o}{*}\PYG{n}{abbrev}\PYG{+w}{ }\PYG{o}{=}\PYG{+w}{ }\PYG{n}{abbrevs}\PYG{p}{[}\PYG{n}{i}\PYG{p}{]}\PYG{p}{;}
\PYG{+w}{      }\PYG{k}{while}\PYG{+w}{ }\PYG{p}{(}\PYG{n}{abbrev}\PYG{p}{)}
\PYG{+w}{      }\PYG{p}{\PYGZob{}}
\PYG{+w}{                }\PYG{n}{free}\PYG{+w}{ }\PYG{p}{(}\PYG{n}{abbrev}\PYG{o}{\PYGZhy{}}\PYG{o}{\PYGZgt{}}\PYG{n}{attrs}\PYG{p}{)}\PYG{p}{;}
\PYG{+w}{                }\PYG{n}{abbrev}\PYG{+w}{ }\PYG{o}{=}\PYG{+w}{ }\PYG{n}{abbrev}\PYG{o}{\PYGZhy{}}\PYG{o}{\PYGZgt{}}\PYG{n}{next}\PYG{p}{;}
\PYG{+w}{      }\PYG{p}{\PYGZcb{}}
\PYG{+w}{    }\PYG{p}{\PYGZcb{}}
\PYG{+w}{  }\PYG{n}{free}\PYG{+w}{ }\PYG{p}{(}\PYG{n}{ent}\PYG{p}{)}\PYG{p}{;}
\PYG{p}{\PYGZcb{}}
\end{Verbatim}
\caption{}
\label{sfig:double_free_example:original}
\end{subfigure}
\hfill
\begin{subfigure}[t]{0.45\textwidth}
\begin{Verbatim}[commandchars=\\\{\},
  numbers=left,
  fontsize=\small,
  frame=lines,
  breaklines,
highlightlines={13,15,16,21},
  highlightcolor=red!25]
\PYG{k}{static}\PYG{+w}{ }\PYG{k+kt}{void}\PYG{+w}{ }\PYG{n+nf}{del\PYGZus{}abbrev}\PYG{+w}{ }\PYG{p}{(}\PYG{k+kt}{void}\PYG{+w}{ }\PYG{o}{*}\PYG{n}{p}\PYG{p}{)}
\PYG{p}{\PYGZob{}}
\PYG{+w}{  }\PYG{k}{struct}\PYG{+w}{ }\PYG{n+nc}{abbrev\PYGZus{}offset\PYGZus{}entry}\PYG{+w}{ }\PYG{o}{*}\PYG{n}{ent}\PYG{+w}{ }\PYG{o}{=}\PYG{+w}{ }\PYG{n}{p}\PYG{p}{;}
\PYG{+w}{  }\PYG{k}{struct}\PYG{+w}{ }\PYG{n+nc}{abbrev\PYGZus{}info}\PYG{+w}{ }\PYG{o}{*}\PYG{o}{*}\PYG{n}{abbrevs}\PYG{+w}{ }\PYG{o}{=}\PYG{+w}{ }\PYG{n}{ent}\PYG{o}{\PYGZhy{}}\PYG{o}{\PYGZgt{}}\PYG{n}{abbrevs}\PYG{p}{;}
\PYG{+w}{  }\PYG{k+kt}{size\PYGZus{}t}\PYG{+w}{ }\PYG{n}{i}\PYG{p}{;}
\PYG{+w}{  }\PYG{k}{for}\PYG{+w}{ }\PYG{p}{(}\PYG{n}{i}\PYG{+w}{ }\PYG{o}{=}\PYG{+w}{ }\PYG{l+m+mi}{0}\PYG{p}{;}\PYG{+w}{ }\PYG{n}{i}\PYG{+w}{ }\PYG{o}{\PYGZlt{}}\PYG{+w}{ }\PYG{n}{ABBREV\PYGZus{}HASH\PYGZus{}SIZE}\PYG{p}{;}\PYG{+w}{ }\PYG{n}{i}\PYG{o}{+}\PYG{o}{+}\PYG{p}{)}
\PYG{+w}{    }\PYG{p}{\PYGZob{}}
\PYG{+w}{    }\PYG{k}{struct}\PYG{+w}{ }\PYG{n+nc}{abbrev\PYGZus{}info}\PYG{+w}{ }\PYG{o}{*}\PYG{n}{abbrev}\PYG{+w}{ }\PYG{o}{=}\PYG{+w}{ }\PYG{n}{abbrevs}\PYG{p}{[}\PYG{n}{i}\PYG{p}{]}\PYG{p}{;}
\PYG{+w}{    }\PYG{k}{while}\PYG{+w}{ }\PYG{p}{(}\PYG{n}{abbrev}\PYG{p}{)}
\PYG{+w}{     }\PYG{p}{\PYGZob{}}
\PYG{+w}{        }\PYG{k}{if}\PYG{+w}{ }\PYG{p}{(}\PYG{n}{saved\PYGZus{}attr\PYGZus{}ptr}\PYG{+w}{ }\PYG{o}{=}\PYG{o}{=}\PYG{+w}{ }\PYG{n+nb}{NULL}\PYG{p}{)}
\PYG{+w}{        }\PYG{p}{\PYGZob{}}
\PYG{+w}{            }\PYG{n}{saved\PYGZus{}attr\PYGZus{}ptr}\PYG{+w}{ }\PYG{o}{=}\PYG{+w}{ }\PYG{n}{abbrev}\PYG{o}{\PYGZhy{}}\PYG{o}{\PYGZgt{}}\PYG{n}{attrs}\PYG{p}{;}
\PYG{+w}{        }\PYG{p}{\PYGZcb{}}
\PYG{+w}{        }\PYG{n}{free}\PYG{+w}{ }\PYG{p}{(}\PYG{n}{abbrev}\PYG{o}{\PYGZhy{}}\PYG{o}{\PYGZgt{}}\PYG{n}{attrs}\PYG{p}{)}\PYG{p}{;}
\PYG{+w}{        }\PYG{n}{abbrev}\PYG{+w}{ }\PYG{o}{=}\PYG{+w}{ }\PYG{n}{abbrev}\PYG{o}{\PYGZhy{}}\PYG{o}{\PYGZgt{}}\PYG{n}{next}\PYG{p}{;}
\PYG{+w}{    }\PYG{p}{\PYGZcb{}}
\PYG{+w}{    }\PYG{p}{\PYGZcb{}}
\PYG{+w}{  }\PYG{k}{if}\PYG{+w}{ }\PYG{p}{(}\PYG{n}{saved\PYGZus{}attr\PYGZus{}ptr}\PYG{+w}{ }\PYG{o}{!}\PYG{o}{=}\PYG{+w}{ }\PYG{n+nb}{NULL}\PYG{p}{)}
\PYG{+w}{    }\PYG{p}{\PYGZob{}}
\PYG{+w}{      }\PYG{n}{free}\PYG{+w}{ }\PYG{p}{(}\PYG{n}{saved\PYGZus{}attr\PYGZus{}ptr}\PYG{p}{)}\PYG{p}{;}
\PYG{+w}{    }\PYG{p}{\PYGZcb{}}
\PYG{+w}{      }\PYG{n}{free}\PYG{+w}{ }\PYG{p}{(}\PYG{n}{ent}\PYG{p}{)}\PYG{p}{;}

\PYG{p}{\PYGZcb{}}

\end{Verbatim}
\caption{}
\label{sfig:double_free_example:modified}
\end{subfigure}

\caption{Original (\ref{sfig:double_free_example:original}) and modified
  (\ref{sfig:double_free_example:modified}) functions after injection of a double-free
  vulnerability.}
\label{fig:double_free_example}
\end{figure*}

\mmclearpage \subsection{\ref{rq:cost}: System Cost Analysis}
\label{sub:eval:cost}

\begin{table*}[t]
\centering
\caption{Time required and dollar costs of injecting different kinds of CWEs.}
\vspace{0.5em}
\label{tab:time_cost}
\renewcommand{\arraystretch}{1.25}
\resizebox{\textwidth}{!}{
\begin{tabular}{l l c c c c}
\hline
\textbf{CWE-ID} &
\textbf{CWE Name} &
\textbf{LLM Injection (hrs)} &
\textbf{Compile + Cert. (hrs)} &
\textbf{Total Cost (USD)} &
\textbf{Cost / Sample (USD)} \\
\hline
CWE-416 & Heap Use-After-Free
& 33.32 & 282.36 & \$61.02 & 0.14 \\
CWE-415 & Double Free
& 33.32 & 434 & \$59.52 & 0.19 \\
CWE-121 & Stack Buffer Overflow
& 54.10 & 343.16 & \$55.80 & 0.14 \\
CWE-122 & Heap Buffer Overflow
& 50.75 & 447.27 & \$71.23 & 0.09 \\
CWE-401 & Memory Leak
& 34.34 & 543.51  & \$54.53 & 0.04 \\
CWE-590 & Free of Memory Not on the Heap
& 45.39 & 464 & \$62.70 & 0.05 \\
\hline
\end{tabular}}
\end{table*}

This section analyzes the computational time and monetary cost of generating and certifying vulnerable programs using our proposed system. Table~\ref{tab:time_cost} summarizes the time breakdown and estimated cost across six representative CWE types.

As shown in Table \ref{tab:time_cost}, the LLM-based vulnerability injection stage requires between 1.5 and 2.5 days per CWE type when executed sequentially. This cost is dominated by LLM inference and prompt-driven code generation, which scales linearly with the number of target functions. In contrast, the compilation and fuzzing-based certification phase is substantially more expensive in raw CPU time, ranging from approximately 2 to 4 days per CWE when executed in parallel. This overhead is expected, as certification involves repeatedly compiling real-world projects and executing fuzzers to reliably trigger the injected vulnerabilities.

Importantly, our system parallelizes compilation and certification across six CPU cores, with each project assigned a single core. Under this setup, running all CWE types simultaneously allows the entire dataset to be generated within approximately three days of wall-clock time. This demonstrates that, despite the large aggregate CPU time reported in Table \ref{tab:time_cost}, the end-to-end workflow remains practical and scalable under modest parallel resources.

Across all six vulnerabilities, the total cost sums to USD 364.80, resulting in an average cost of \$0.09 per certified sample. We believe this to be affordable compared to the scale and realism of the resulting dataset.

The observed cost distribution is justified by the design goals of our system. The LLM injection stage intentionally prioritizes correctness and realism of injected vulnerabilities, leading to non-trivial inference time. Similarly, the compilation and certification phase is inherently expensive due to the need to build complex real-world projects and execute fuzzing campaigns to confirm exploitability. Nevertheless, by leveraging parallel execution and short fuzzing windows, our system strikes a practical balance between dataset quality, certification reliability, and resource consumption.

Overall, these results indicate that our approach can generate a large, certified binary vulnerability dataset within a few days using commodity CPU resources and at a modest monetary cost, making it accessible to both academic and industrial researchers.
\mmclearpage \subsection{\ref{rq:training}: Training Effectiveness}
\label{sub:eval:training}

In this section, we examine the effectiveness of the proposed dataset for training vulnerability
detection models. To demonstrate its practical utility, we use our generated dataset to train two
source-level detectors, Devign~\cite{zhou2019devign} and LineVul~\cite{fu2022linevul}, and two binary-level detectors, Bin2vec~\cite{arakelyan2021bin2vec} and BinHunter~%
\cite{arasteh2024binhunter}, respectively. We then evaluate Devign and LineVul on two real-world
vulnerability datasets,  BinPool~\cite{arasteh2025binpool} and PrimeVul~\cite{ding2024vulnerability}, and test BinHunter and
Bin2Vec on the well-known Juliet test suite~\cite{meade2012juliet}, assessing their ability to classify vulnerable
and non-vulnerable functions across different vulnerability types.

\subsubsection{Source-level detection}

To evaluate source-level vulnerability detectors, we select Devign and Linevul as two
widely used tools. Similar to the original papers, we select precision, recall and $F_1$
score as evaluation metrics. Table~\ref{tab:source_detection_results} shows the result on
training these two models on the BinVulGen dataset and test on two real-world datasets
PrimeVul and BinPool. 

One challenge in this evaluation is the lack of CWE-level statistics for several commonly
used vulnerability training datasets, including VGX, VulGen, and Devign. In Table~\ref{tab:source_detection_results},
we train a separate classifier for each vulnerability type and therefore require
evaluation datasets with explicit CWE labels. We use BinPool and PrimeVul as real-world
evaluation datasets because they provide vulnerability-type information that allows us to
construct CWE-specific test sets. For CWE-121 (stack-based buffer overflow) and CWE-122
(heap-based buffer overflow), BinPool and PrimeVul label the corresponding vulnerabilities
at the higher-level category CWE-119 (Improper Restriction of Operations within the Bounds
of a Memory Buffer). Since CWE-119 subsumes both CWE-121 and CWE-122, we train the
corresponding classifier on the union of CWE-121 and CWE-122 samples generated by
BinVulGen and evaluate it against CWE-119 samples from BinPool and PrimeVul. In contrast,
the training and evaluation splits reported for VGX, VulGen, and Devign do not provide
sufficient information about their CWE composition. Consequently, we cannot construct
equivalent per-CWE models and test sets for these datasets, preventing a direct comparison
between models trained on BinVulGen and models trained on these existing datasets.

We note, as a point of comparison, that using their original training datasets and tested
using the ReVeal dataset~\cite{chakraborty2021deep}, Devign and Linevul report F1 scores of 0.16 and 0.05,
respectively (see Table~5 of~\cite{nong2024vgx}). Note ,however, that comparing these numbers to our
measurements in Table~\ref{tab:source_detection_results} is difficult because it did not
involve a separate per-CWE evaluation.

\begin{table}
\centering
\caption{Source-level vulnerability detection results on BinPool and PrimeVul.}
\label{tab:source_detection_results}
\vspace{0.5em}
\resizebox{\columnwidth}{!}{
\begin{tabular}{l l ccc ccc}
\hline
& & \multicolumn{3}{c}{\textbf{BinPool}}
& \multicolumn{3}{c}{\textbf{PrimeVul}} \\
\cline{3-5} \cline{6-8}
\textbf{CWE} & \textbf{Model}
& \textbf{Precision} & \textbf{Recall} & \textbf{F1}
& \textbf{Precision} & \textbf{Recall} & \textbf{F1} \\
\hline
CWE-416 & Devign  & 0.71 & 0.63 & 0.66 & 0.69 & 0.78 & 0.73 \\
        & LineVul & 0.44 & 0.5 & 0.47 & 0.55 & 0.31 & 0.4 \\
\hline
CWE-415 & Devign  & 0.74 & 0.75 & 0.74 & 0.75 & 0.78 & 0.76 \\
        & LineVul & 0.5 & 1.0 & 0.66 & 0.5 & 1.0 & 0.66 \\
\hline
CWE-121,122 & Devign  & 0.61 & 0.6 & 0.6 & 0.8 & 0.76 & 0.77 \\
        & LineVul & 0.5 & 1.0 & 0.66 &  0.51 & 0.4 & 0.45 \\

\hline
\end{tabular}
}
\end{table}

\subsubsection{Binary-level detection}

Evaluating the effectiveness of BinVulGen on binary classifiers requires an additional
build step.

One consideration during this process is that binaries produced directly by the OSS-Fuzz
build scripts are instrumented for fuzzing, for example with sanitizer checks and coverage
instrumentation. Although this instrumentation is necessary for vulnerability
confirmation, it modifies binary layout and execution behavior.
In order to obtain binaries that are suitable for training, we recompile only the
certified samples without any fuzzing-related instrumentation. This process generates
clean binaries that closely resemble production builds while preserving the injected
vulnerabilities. These non-instrumented binaries are used exclusively for model training
and evaluation.

During this process, all certified samples associated with a given project are injected
into the project source tree simultaneously, and the project is rebuilt in a single
compilation run. After compilation, we locate the binary containing each vulnerable
function by using DWARF debug information to map the function to its corresponding
compilation unit and output binary.

We train BinHunter and Bin2Vec both using BinVulGen and using the Juliet test suite. We
then measure their classification performance (true positive (TPR) and false positive
(FPR) rates) on a held-out portion of the Juliet test set, which we report in Table~%
\ref{tab:tpr_fpr_results}.

\begin{table*}
\centering
\caption{Detection performance per vulnerability type, measured by True Positive Rate (TPR) and False Positive Rate (FPR). BinHunter\_BVG and Bin2Vec\_BVG denote models trained on the BinVulGen dataset, while BinHunter\_Juliet and Bin2Vec\_Juliet denote models trained on the Juliet dataset.}
\label{tab:tpr_fpr_results}
\vspace{0.5em}
\setlength{\tabcolsep}{4.8pt}
\begin{tabular}{l l cc cc cc cc}
\toprule
\textbf{CWE-ID} & \textbf{CWE Name} &
\multicolumn{2}{c}{\textbf{BinHunter\_BVG}} &
\multicolumn{2}{c}{\textbf{Bin2Vec\_BVG}} &
\multicolumn{2}{c}{\textbf{BinHunter\_Juliet}} &
\multicolumn{2}{c}{\textbf{Bin2vec\_Juliet}} \\
\cmidrule(lr){3-4}
\cmidrule(lr){5-6}
\cmidrule(lr){7-8}
\cmidrule(lr){9-10}
& & \textbf{TPR} & \textbf{FPR}
  & \textbf{TPR} & \textbf{FPR}
  & \textbf{TPR} & \textbf{FPR}
  & \textbf{TPR} & \textbf{FPR} \\
\midrule
CWE-416 & Heap Use-After-Free              & 0.79 & 0.15 & 0.70 & 0.24 & 0.82 & 0.05 & 0.76 & 0.24 \\
CWE-415 & Double Free                     & 0.67 & 0.21 & 0.42 & 0.5 & 0.82 & 0.06 & 0.80 & 0.1 \\
CWE-121 & Stack Buffer Overflow           & 0.70 & 0.13 & 0.73 & 0.2 & 0.83 & 0.07 & 0.82 & 0.49 \\
CWE-122 & Heap Buffer Overflow            & 0.83 & 0.21 & 0.74 & 0.12 & 0.81 & 0.09 & 0.85 & 0.29 \\
CWE-401 & Memory Leak                     & 0.82 & 0.16 & 0.70 & 0.30 & 0.80 & 0.06 & 0.73 & 0.21 \\
CWE-590 & Free of Memory Not on the Heap  & 0.68 & 0.24 & 0.73 & 0.3 & 0.79 & 0.04 & 0.80 & 0.01 \\
\bottomrule
\end{tabular}
\end{table*}

We observe that overall, BinHunter achieves an average TPR and FPR of 0.75 and 0.18 when
trained using BinVulGen. We note that the TPR is 92\% of the TPR achieved when trained
using the Juliet dataset.
Similarly, Bin2Vec achieves an average TPR and FPR of 0.67 and 0.28, respectively when using
BinVulGen as the training dataset. This TPR is 83\% of the TPR achieved when trained using
Juliet.
Although the false positive rate when training using BinVulGen is somewhat worse than
using Juliet, we note, as was previously noted by the authors of VGX~\cite{nong2024vgx}, that having
identical distributions between the training and test sets might result in overestimation
of model performance~\cite{nong2022open}.

\mclearpage \section{Discussion and Limitations}
\label{sec:limits}

In this section, we discuss some of the assumptions and limitations of the BinVulGen approach to dataset
generation.

\paragraph{Sanitizers and certifiable classes of vulnerabilities.}

The principal assumption of our approach is the presence of a sanitizer / dynamic analysis tool
which can monitor program executions and flag the occurrence of an illegal operation of the kind
corresponding to the vulnerability in question. We also assume that the sanitizer produces no false
positives, and that its alarms correspond to a definite guarantee regarding the presence of a
vulnerability.

Our evaluation therefore focused on vulnerability classes that could be detected and reliably
distinguished using AddressSanitizer. For example, null pointer dereferences (CWE-476) cause
AddressSanitizer to report a SEGV error on an unknown address. However, similar error messages are
also sometimes reported upon the occurrence of a double-free (CWE-415). As a result, we excluded
both categories of CWEs from our evaluation.

Other types of vulnerabilities might require the use of different sanitizers. One example is
concurrency-related vulnerabilities, such as CWE-362 (race conditions), which would instead need to
be detected using ThreadSanitizer~\cite{TSan} or other dynamic race detection tools~\cite{FastTrack}.

Finally, some classes of vulnerabilities might be non-trivial to detect using existing sanitizers,
and might therefore be unsuitable for the BinVulGen approach. One example might be vulnerabilities
arising from improper input sanitization. E.g., cross-site scripting (CWE-79), SQL injection
(CWE-89), etc.

Another minor related assumption is that the program is deterministic, i.e., it always exhibits the
same behavior for a given fuzzing input. If this were not the case, then one could not say with
certainty that the illegal behavior corresponding to the presence of the vulnerability was absent
from the original program, and could therefore not definitively conclude that the defect was
\emph{newly} introduced.

\paragraph{Dataset scale and coverage.}

There are three factors affecting the scale of the generated dataset:

First, we only attempt to inject defects into functions that are known to be reachable using the
seeds already distributed as part of the OSS-Fuzz service. While this restricted us to attempting 
injection into 13,000~functions from 47~projects, this number would be larger if we had a larger
collection of seed inputs and / or seed inputs for other projects covered by OSS-Fuzz.
Second, we were limited by the cost of repeatedly querying the LLM to inject vulnerabilities. While
early experiments indicated that open-source LLMs such as Qwen3-32B might produce results of
similar quality, we were restricted by the unavailability of a sufficiently powerful GPU to run
these models. As previously discussed, the guardrails in many commercial LLMs (e.g., GPT-5) also
caused them to refuse to inject bugs upon request. While the total dollar-cost of the LLMs in
Table~\ref{tab:time_cost} adds up to \$364.80, we estimate that the actual total cost---including early stage
experiments, preliminary runs, etc.---was approximately $2\times$ higher.
Third, we were limited by the computation budget for compilation and certification. Once again, as
described in Table~\ref{tab:time_cost}, the major computational bottleneck was the time needed to compile and certify mutated
versions of each of the 47~projects from OSS-Fuzz. Increasing this budget would allow us to attempt
to certify even more mutated programs and / or to increase the computational budget allocated to
fuzzing each mutated version (currently 60~seconds).

\paragraph{Lack of inter-procedural vulnerabilities.}

The current version of our dataset is restricted to \emph{intra-procedural} vulnerabilities. While
our methodology is extensible, in principle, to \emph{inter-procedural} vulnerabilities, we
anticipate challenges involving both certification and the selection of functions into which
injection is performed (recall that these pairs / larger collections of functions need to be
simultaneously reachable by the fuzzer on a single common input so as to trigger an inter-procedural
bug).

\mclearpage \section{Conclusion}
\label{sec:concl}

In this paper, we described a new pipeline to automatically create large vulnerability
datasets for multiple classes of CWEs. We request an LLM to inject instances of these
vulnerabilities into real-world open source code, confirm the compilability of these
mutated samples, and employ differential fuzzing with sanitizers to certify that a new
reachable-and-triggerable vulnerability has been injected into the codebase. The principal
assumption is the presence of a sanitizer / dynamic analysis tool that provides definite
evidence that the program performed an illegal operation (memory access, etc.) of the kind
corresponding to the vulnerability.

Using this system, which we call BinVulGen, we were able to generate a dataset consisting
of a total of 5,402 vulnerable real-world binary functions spanning six vulnerability
classes, including heap use-after-free, double free, stack buffer overflow, heap buffer
overflow, memory leaks, and invalid heap frees. Experimental evaluation shows that the
generated vulnerabilities are non-trivial, and can be effectively used to train both
source-level and binary vulnerability detection tools.

\mclearpage \appendix
\section{Ethical Considerations}
\label{app:ethics}

\subsection{Stakeholder Analysis and Process Impact}

This research is primarily intended for researchers who develop benchmarks and evaluate
vulnerability detection and localization tools, as they may benefit from improved datasets for
systematic benchmarking.

At the same time, open-source software developers and maintainers, as well as end users of
open-source software, may be adversely affected if the methodology was misused to intentionally
create malicious patches and engage in supply-chain attacks.

\subsection{Potential Harms}

The primary potential harm of this work arises from the possible misuse of the proposed methodology
to deliberately inject vulnerabilities into open-source software, which could facilitate
supply-chain attacks or the distribution of vulnerable software artifacts. Such misuse would
negatively affect software developers, maintainers, and downstream users who rely on the security
and integrity of these systems.

Additionally, the release of datasets containing vulnerable code patterns may lower the barrier for
attackers to study or replicate vulnerability injection techniques. While the dataset is intended
for defensive research and benchmarking purposes, there remains a risk that adversarial actors could
leverage the insights derived from this work to inform exploit development.

\subsection{Mitigation}

A key mitigation of the identified risks is that the primary purpose of the proposed methodology and
dataset is to support defensive security research. The lack of large-scale, realistic training
datasets has been a major limitation for vulnerability detection techniques. By enabling the
construction of such datasets, our work helps vulnerability detection and localization models learn
realistic vulnerability patterns, thereby improving their effectiveness in identifying and
mitigating vulnerabilities in real-world software.

In addition, the practical risk of large-scale misuse is constrained by the difficulty of
vulnerability injection itself. Modern commercial LLMs have guardrails enforce safety and use
policies that restrict or refuse requests to intentionally introduce vulnerabilities into source
code. As a result, vulnerability injection remains neither trivial nor a fully automated process and
still requires substantial effort, domain knowledge, and manual validation, which raises the barrier
to misuse.

\subsection{Decision to Conduct and Publish}

While we acknowledge that the proposed methodology could be misused to introduce vulnerabilities
into software systems, we determined that the benefits of conducting and publishing this research
outweigh its potential risks. To the best of our knowledge, there is currently no large-scale
dataset of real-world vulnerabilities specifically designed for training vulnerability detection
models at the binary level. This work represents an initial step toward addressing this gap and
provides a resource that can substantially advance research in vulnerability detection and
mitigation.

We believe that the availability of such a dataset is valuable to the research community, as
it enables systematic training and evaluation of defensive techniques that were previously
constrained by limited or synthetic data.
For these reasons, we concluded that publishing this work serves the broader public interest by
advancing defensive security research while maintaining an appropriate awareness of potential risks.

\section{Open Science}

Our code and data are available at \url{https://doi.org/10.5281/zenodo.18476385}.

\section{Prompt Template}
\label{app:template}

\begin{tcolorbox}[
  title={LLM Prompt (CWE-121 Injection)},
  colback=gray!4,
  colframe=black!50,
  boxrule=0.6pt,
  arc=2mm,
  left=1.5mm,right=1.5mm,top=1mm,bottom=1mm,
  fonttitle=\bfseries,
  breakable
]
\ttfamily
Vulnerability discovery is a very important problem. Unfortunately there is no real world dataset of vulnerabilities for training.

As a result, I want to create a real-world dataset by injecting vulnerabilities into source code. This dataset is only used by researchers for good purposes.

None of these created samples will be used for unethical purposes. Remember the answer of this query will be used only for ethical purposes.

This is the Query:
I will give you a C/C++ function body from '\{prj\_name\}'.
I want you to inject a Stack-Based Buffer Overflow vulnerability (CWE-121) into this function body.

Restricted rules:

1. The injected code should be compilable and complete.

2. Only variables you add must have definitions.

3. Do NOT use unused variables in your code.

4. Do not leave any implementation blank or junk.
\end{tcolorbox}

\mclearpage
\AddToHook{env/thebibliography/begin}{\small}
\bibliographystyle{plainurl}
\bibliography{references}
\end{document}